\documentclass[aps,prd,10pt,onecolumn,showkeys,superscriptaddress,floatfix]{revtex4-2}
\usepackage{times}
\usepackage{amsmath,amssymb,amsfonts}
\usepackage{mathrsfs}
\usepackage{bm}
\usepackage{xcolor}
\usepackage{booktabs}
\usepackage{graphicx}
\graphicspath{{./}{figures/}}
\usepackage{hyperref}
\usepackage{orcidlink}
\hypersetup{colorlinks=true, linkcolor=blue, citecolor=cyan, urlcolor=blue}
\newcommand{\LMM}{\mathcal{L}_{\rm MM}}
\newcommand{\Lm}{\mathcal{L}_{\rm m}}

\begin{document}

\title{Exact dyonic ModMax black holes in Kalb--Ramond gravity:\\ thermodynamics, shadows and quasinormal modes}

\author{Ahmad Al-Badawi \orcidlink{0000-0002-3127-3453}}
\email[Email: ]{ahmadbadawi@ahu.edu.jo}
\affiliation{Department of Physics, Al-Hussein Bin Talal University, 71111, Ma'an, Jordan.}

\author{Shokhzod Jumaniyozov \orcidlink{0009-0009-6254-5608}}
\email[Email: ]{sh.jumaniyozov@newuu.uz}
\affiliation{Kimyo International University in Tashkent, Shota Rustaveli Street 156, Tashkent 100121, Uzbekistan}
\affiliation{Tashkent State Technical University, Tashkent 100095, Uzbekistan}

\begin{abstract}
We construct and study static black holes carrying both electric and magnetic charge in Lorentz-violating Kalb--Ramond (KR) gravity sourced by ModMax nonlinear electrodynamics. We first write the complete covariant field equations for the metric, the KR two-form and the gauge field, and reduce them on the most general static, $SO(3)$-invariant configuration, in which the KR field has both a radial component $E(r)\,dt\wedge dr$ and an angular component $W(r)\sin\theta\,d\theta\wedge d\phi$. With only the trace-type coupling $\eta B_{\alpha\beta}B^{\alpha\beta}\mathcal L_{\rm MM}$ and a smooth KR potential, no dyonic solution exists when the Lorentz-violation parameter $\ell$ and the magnetic charge $Q_m$ are both nonzero; the Reissner--Nordstr\"om-type metric used in earlier work then violates the KR equation at order $\ell Q_m^2$. The tensor coupling $(B_{\alpha\beta}F^{\alpha\beta})^2$ does not cure this, because it sources the angular component $W$. We show that adding the coupling $\eta_1 B^{\mu\alpha}B^{\nu}{}_{\alpha}F_{\mu\beta}F_{\nu}{}^{\beta}$, which is even in $W$, gives an exact solution of all field equations with $W=0$, provided $\eta b^2=-\ell/(1-2\ell)$ and $\eta_1 b^2=4\ell(1-\ell)e^{\gamma}/(1-2\ell)$. The metric function is $f(r)=1/(1-\ell)-2M/r+e^{-\gamma}[Q_e^2/(1-\ell)^2+Q_m^2/(1-2\ell)]/r^2$, and the KR potential vanishes on shell. The solution is unique within the static ansatz, reduces to the dyonic ModMax black hole at $\ell=0$ and to the linear-electrodynamics dyonic KR metric at $\gamma=0$, and was checked component by component with two independent symbolic computations. We then study its horizons and extremality, thermodynamics (first law, Smarr relation, heat capacity), curvature invariants and effective energy conditions, photon sphere and shadow, and scalar quasinormal modes. The quasinormal modes are computed with a Chebyshev spectral method that reproduces the Schwarzschild value $M\omega=0.48364-0.09676i$ ($l=2$), and are cross-checked with third-order WKB.
\end{abstract}


\maketitle

%=====================================================================
\section{Introduction}\label{sec:intro}
%=====================================================================

The images of M87* and Sgr~A* by the Event Horizon Telescope~\cite{EHT2019M87,EHT2022SgrA}, together with gravitational-wave observations, make the strong-field region of black holes a testing ground for extensions of General Relativity (GR). Exact solutions of well-defined theories are the starting point of such tests, because they allow horizon structure, thermodynamics, shadows and ringdown to be predicted without uncontrolled approximations.

Lorentz invariance may be broken spontaneously when a tensor field acquires a vacuum expectation value (VEV). This possibility was found in string theory by Kosteleck\'y and Samuel~\cite{KosteleckySamuel1989} and organized in the Standard-Model Extension~\cite{ColladayKostelecky1997}; its gravitational version is the bumblebee model~\cite{BluhmKostelecky2005,BertolamiParamos2005,Bluhm_2008}. The natural rank-two generalization is the antisymmetric Kalb--Ramond (KR) field $B_{\mu\nu}$~\cite{KalbRamond1974}, for which a self-interacting model with spontaneous Lorentz violation was formulated by Altschul \emph{et al.}~\cite{Altschul2010}. Coupling the KR VEV non-minimally to the Ricci tensor leads to black holes in which the Lorentz-violation parameter $\ell$ appears explicitly in the metric~\cite{Lessa2020,StaticSphericalKR2023,StaticNeutralKR2024}. Electrically charged solutions were obtained by Duan, Zhao and Yang~\cite{ElectricKR2024}, and the KR black holes have been studied through shadows, quasinormal modes, lensing and particle dynamics~\cite{ChargedKRShadowQNM2025,Badawiii,LSBConstraintsKR2024,KRLVComparative2024,AHMED2026102315,ALBADAWI2025102076,GlobalMonopoleKR2025}. Solar-system tests constrain $\ell$ to be very small; for example, light deflection gives $-1.1\times10^{-10}\le\ell\le5.4\times10^{-10}$ and the perihelion shift of Mercury gives $-3.7\times10^{-12}\le\ell\le1.9\times10^{-11}$~\cite{StaticSphericalKR2023}.

ModMax electrodynamics~\cite{Bandos2020ModMax,Bandos2020pform,Kosyakov:2020wxv} is the unique one-parameter nonlinear extension of Maxwell theory that keeps both conformal invariance and electromagnetic duality invariance. Its parameter $\gamma\ge0$ controls a birefringence of the vacuum, and $\gamma=0$ gives back Maxwell theory. Static ModMax black holes were found by Flores-Alfonso \emph{et al.}~\cite{Flores2021}, whose dyonic metric is $f=1-2M/r+e^{-\gamma}(Q_e^2+Q_m^2)/r^2$; rotating, multi-centre and other generalizations followed~\cite{Kubiznak2022ModMax,AyonBeato2024,FloresAlfonso2025Multi,ModMaxSwirling2024,ModMaxIntegrable2026}, as did studies of light propagation, scattering and observational constraints~\cite{GuzmanBreton2023,ModMaxWGC2025,ModMaxScalarScatter2025,ModMaxEHTGravity2026}.

The purely electric KR black hole sourced by ModMax was obtained in Refs.~\cite{Sekhmani2025Phantom,SekhmaniEHT2026}, and its properties were analysed in Refs.~\cite{ALBADAWI2025102076,BranchModMaxKR2026,ModMaxPFDM2026}. Dyonic configurations have been discussed in Refs.~\cite{AhmedSilva2026,LinLiuLiu2026,ChargedKRLVBackground2026}. In Ref.~\cite{AhmedSilva2026} the dyonic metric is stated without the underlying action or field equations, so it cannot be checked. For linear electrodynamics, Lin, Liu and Liu~\cite{LinLiuLiu2026} obtained $f=1/(1-\ell)-2M/r+Q^2/[(1-\ell)^2r^2]+p^2/[(1-2\ell)r^2]$ with two electromagnetic--KR couplings.

The first version of this manuscript proposed a dyonic KR--ModMax metric that, as both referees pointed out, is not a solution of the full set of field equations when $\ell Q_m\neq0$. In this revised work we start from an explicit action and its covariant field equations and solve the problem exactly. Our results are:
\begin{enumerate}
\item We write the complete covariant equations of motion (Sec.~\ref{sec:theory}) and reduce them on the most general static, spherically symmetric configuration, which includes the angular KR component $W(r)\sin\theta\,d\theta\wedge d\phi$ (Sec.~\ref{sec:reduction}).
\item With only the trace coupling $\eta B^2\LMM$ and a smooth potential, a dyonic solution with $\ell Q_m\neq0$ does not exist. The metric of the first version needs a Lagrange-multiplier force $\lambda=-4\ell Q_m^2e^{-\gamma}/(b^2r^4)$ to be a solution.
\item The tensor coupling $(B_{\alpha\beta}F^{\alpha\beta})^2$ of Ref.~\cite{LinLiuLiu2026} is linear in $W$ in the dyonic sector, so with $W=0$ the $\theta\phi$ component of the KR equation is not satisfied.
\item The coupling $\eta_1B^{\mu\alpha}B^{\nu}{}_{\alpha}F_{\mu\beta}F_{\nu}{}^{\beta}$ is even in $W$. With it, $W=0$ is consistent and the system has an exact dyonic solution with vanishing on-shell potential, Eq.~\eqref{function}. This solution is new for $\gamma\neq0$; at $\gamma=0$ it gives the metric of Ref.~\cite{LinLiuLiu2026}, now within a theory in which all KR equations hold.
\end{enumerate}
We then study the horizon structure, thermodynamics, energy conditions, shadow and scalar quasinormal modes of the solution (Secs.~\ref{sec:horizons}--\ref{sec:qnm}). The quasinormal modes are computed with a spectral method that is validated against the Schwarzschild spectrum.

We use units $G=c=1$ and signature $(-,+,+,+)$. Figures use the illustrative values $\ell=0$--$0.3$. These are far above the observational bounds quoted above; they are chosen only to make the $\ell$-dependence visible.

%=====================================================================
\section{Theory and covariant field equations}\label{sec:theory}
%=====================================================================

\subsection{Action}

We consider Einstein gravity coupled to a self-interacting KR two-form $B_{\mu\nu}=-B_{\nu\mu}$ with field strength $H_{\mu\nu\rho}=\partial_\mu B_{\nu\rho}+\partial_\nu B_{\rho\mu}+\partial_\rho B_{\mu\nu}$, and to a $U(1)$ gauge field $A_\mu$ with $F_{\mu\nu}=\partial_\mu A_\nu-\partial_\nu A_\mu$. The action is
\begin{equation}
\mathcal S=\frac{1}{16\pi}\int d^4x\sqrt{-g}\,\Big[R-\frac16H_{\mu\nu\rho}H^{\mu\nu\rho}-V(X)+\xi_2B^{\rho\mu}B^{\nu}{}_{\mu}R_{\rho\nu}+\Lm\Big],\qquad X\equiv B_{\mu\nu}B^{\mu\nu}+b^2,
\label{Main_Action}
\end{equation}
where $b^2>0$ is a constant. The potential $V$ has its minimum at $X=0$ with $V(0)=V'(0)=0$; a typical choice is $V=\tfrac12\kappa X^2$. A coupling $\xi_3B_{\mu\nu}B^{\mu\nu}R$ only rescales Newton's constant on the vacuum $X=0$, so we omit it, as in Refs.~\cite{StaticSphericalKR2023,ElectricKR2024}. The gauge sector is
\begin{equation}
\Lm=4\big(1+\eta\,B_{\alpha\beta}B^{\alpha\beta}\big)\LMM(\mathcal S,\mathcal P)\;-\;\eta_1\,B^{\mu\alpha}B^{\nu}{}_{\alpha}F_{\mu\beta}F_{\nu}{}^{\beta},
\label{Lm}
\end{equation}
\begin{equation}
\LMM=-\mathcal S\cosh\gamma+\sqrt{\mathcal S^2+\mathcal P^2}\,\sinh\gamma,\qquad
\mathcal S=\frac14F_{\mu\nu}F^{\mu\nu},\qquad \mathcal P=\frac14F_{\mu\nu}\tilde F^{\mu\nu},\qquad \tilde F^{\mu\nu}=\frac12\epsilon^{\mu\nu\rho\sigma}F_{\rho\sigma},
\label{ModMax}
\end{equation}
with $\epsilon^{0123}=-1/\sqrt{-g}$. The ModMax Lagrangian $\LMM$ is that of Refs.~\cite{Bandos2020ModMax,Kosyakov:2020wxv}; at $\gamma=0$, $4\LMM=-F_{\mu\nu}F^{\mu\nu}$, which is the Maxwell term in the normalization in which the Reissner--Nordstr\"om (RN) metric is $1-2M/r+Q^2/r^2$. The interaction Lagrangian is therefore
\begin{equation}
\mathcal L_{\rm int}=4\eta\,B_{\alpha\beta}B^{\alpha\beta}\,\LMM-\eta_1\,B^{\mu\alpha}B^{\nu}{}_{\alpha}F_{\mu\beta}F_{\nu}{}^{\beta}.
\label{Lint}
\end{equation}
The first term is the trace-type coupling used in the electric KR--ModMax solution~\cite{Sekhmani2025Phantom}. The second is a tensor-type coupling. It differs from the coupling $\gamma_1(B_{\alpha\beta}F^{\alpha\beta})^2$ of Refs.~\cite{ElectricKR2024,LinLiuLiu2026}, and the reason for this choice is explained in Sec.~\ref{sec:reduction}. Both terms in \eqref{Lint} are built only from $B_{\mu\nu}$, $F_{\mu\nu}$ and the metric, so the action is diffeomorphism and $U(1)$ gauge invariant. (In the first version, Eq.~(7) contained the misprint ``$B*_{\alpha\beta}$''; it stood for $B_{\alpha\beta}$.)

\subsection{Field equations}

Varying \eqref{Main_Action} with respect to $g^{\mu\nu}$, $B_{\mu\nu}$ and $A_\mu$ gives the following equations, written before any ansatz is imposed.

\emph{(i) Metric equation.}
\begin{equation}
G_{\mu\nu}=T^{\rm KR}_{\mu\nu}+T^{\rm m}_{\mu\nu},
\label{EinsteinEq}
\end{equation}
\begin{align}
T^{\rm KR}_{\mu\nu}={}&\frac12H_{\mu\alpha\beta}H_{\nu}{}^{\alpha\beta}-\frac1{12}g_{\mu\nu}H^2+2V'B_{\mu\alpha}B_{\nu}{}^{\alpha}-\frac12g_{\mu\nu}V\nonumber\\
&+\xi_2\Big[\frac12g_{\mu\nu}B^{\alpha\gamma}B^{\beta}{}_{\gamma}R_{\alpha\beta}-B^{\alpha}{}_{\mu}B^{\beta}{}_{\nu}R_{\alpha\beta}-B^{\alpha\beta}B_{\mu\beta}R_{\nu\alpha}-B^{\alpha\beta}B_{\nu\beta}R_{\mu\alpha}\nonumber\\
&+\frac12\nabla_\alpha\nabla_\mu\big(B^{\alpha\beta}B_{\nu\beta}\big)+\frac12\nabla_\alpha\nabla_\nu\big(B^{\alpha\beta}B_{\mu\beta}\big)-\frac12\nabla^\alpha\nabla_\alpha\big(B_{\mu}{}^{\gamma}B_{\nu\gamma}\big)-\frac12g_{\mu\nu}\nabla_\alpha\nabla_\beta\big(B^{\alpha\gamma}B^{\beta}{}_{\gamma}\big)\Big],
\label{TKR}
\end{align}
which is the KR stress tensor of Refs.~\cite{StaticSphericalKR2023,LinLiuLiu2026} written in our normalization. The matter part is $T^{\rm m}_{\mu\nu}=\frac12g_{\mu\nu}\Lm-\partial\Lm/\partial g^{\mu\nu}$. Using $\partial\mathcal S/\partial g^{\mu\nu}=\frac12F_{\mu\alpha}F_{\nu}{}^{\alpha}$ and $\partial\mathcal P/\partial g^{\mu\nu}=\frac12g_{\mu\nu}\mathcal P$ (the second because $\sqrt{-g}\,\mathcal P$ does not depend on the metric), we find
\begin{align}
T^{\rm m}_{\mu\nu}={}&2\big(1+\eta B^2\big)\Big[g_{\mu\nu}\big(\LMM-\mathcal L_{\mathcal P}\mathcal P\big)-\mathcal L_{\mathcal S}F_{\mu\alpha}F_{\nu}{}^{\alpha}\Big]-8\eta\,\LMM\,B_{\mu\alpha}B_{\nu}{}^{\alpha}\nonumber\\
&-\frac{\eta_1}{2}g_{\mu\nu}\,B^{\rho\alpha}B^{\sigma}{}_{\alpha}F_{\rho\beta}F_{\sigma}{}^{\beta}\nonumber\\
&+\eta_1\Big[2\,(BBFF)_{(\mu\nu)}+(BFFB)_{\mu\nu}+(FBBF)_{\mu\nu}\Big],
\label{Tm}
\end{align}
where $B^2\equiv B_{\alpha\beta}B^{\alpha\beta}$, $\mathcal L_{\mathcal S}=\partial\LMM/\partial\mathcal S=-\cosh\gamma+\sinh\gamma\,\mathcal S/\sqrt{\mathcal S^2+\mathcal P^2}$, $\mathcal L_{\mathcal P}=\partial\LMM/\partial\mathcal P=\sinh\gamma\,\mathcal P/\sqrt{\mathcal S^2+\mathcal P^2}$, and the matrix products are $(BBFF)_{\mu\nu}=B_{\mu}{}^{\alpha}B_{\alpha}{}^{\beta}F_{\beta}{}^{\gamma}F_{\gamma\nu}$, $(BFFB)_{\mu\nu}=B_{\mu}{}^{\alpha}F_{\alpha}{}^{\beta}F_{\beta}{}^{\gamma}B_{\gamma\nu}$ and $(FBBF)_{\mu\nu}=F_{\mu}{}^{\alpha}B_{\alpha}{}^{\beta}B_{\beta}{}^{\gamma}F_{\gamma\nu}$. At $\eta=\eta_1=0$ the ModMax part satisfies $T^{\rm m\,\mu}{}_{\mu}=0$, because $\LMM$ is homogeneous of degree one in $(\mathcal S,\mathcal P)$.

\emph{(ii) KR equation.}
\begin{equation}
\nabla_\lambda H^{\lambda\mu\nu}=2V'B^{\mu\nu}-8\eta\,\LMM\,B^{\mu\nu}-\xi_2\big(R^{\mu}{}_{\alpha}B^{\alpha\nu}-R^{\nu}{}_{\alpha}B^{\alpha\mu}\big)-\eta_1\big(\mathcal M^{\mu\nu}-\mathcal M^{\nu\mu}\big),
\qquad \mathcal M^{\mu\nu}\equiv B^{\mu\alpha}F_{\alpha}{}^{\beta}F_{\beta}{}^{\nu}.
\label{KReq}
\end{equation}

\emph{(iii) Generalized Maxwell equations.}
\begin{equation}
\nabla_\mu\mathcal G^{\mu\nu}=0,\qquad \nabla_\mu\tilde F^{\mu\nu}=0,\qquad
\mathcal G^{\mu\nu}\equiv-\Big[\big(1+\eta B^2\big)\big(\mathcal L_{\mathcal S}F^{\mu\nu}+\mathcal L_{\mathcal P}\tilde F^{\mu\nu}\big)+\frac{\eta_1}{2}\big(\mathcal N^{\mu\nu}-\mathcal N^{\nu\mu}\big)\Big],\quad
\mathcal N^{\mu\nu}\equiv F^{\mu\alpha}B_{\alpha}{}^{\beta}B_{\beta}{}^{\nu}.
\label{Maxwell}
\end{equation}
The second equation is the Bianchi identity. The electric and magnetic charges are defined as fluxes,
\begin{equation}
Q_e=\frac1{4\pi}\oint_{S^2}\star\mathcal G,\qquad Q_m=\frac1{4\pi}\oint_{S^2}F.
\label{charges}
\end{equation}
At $\gamma=\eta=\eta_1=0$, $\mathcal G=F$ and $Q_e$ is the usual electric charge.

The sign conventions in Eqs.~\eqref{Tm}--\eqref{Maxwell} were checked by comparing them with a direct (brute-force) symbolic differentiation of the Lagrangian with respect to a general symmetric inverse metric and a general antisymmetric $B_{\mu\nu}$ (Sec.~\ref{sec:verification}).

%=====================================================================
\section{Static, spherically symmetric configurations}\label{sec:reduction}
%=====================================================================

\subsection{The most general ansatz}

The most general static, $SO(3)$-invariant configuration is
\begin{align}
ds^2&=-a(r)\,dt^2+h(r)\,dr^2+c(r)\,d\Omega^2,\label{metric_gen}\\
B&=E(r)\,dt\wedge dr+W(r)\sin\theta\,d\theta\wedge d\phi,\label{B_gen}\\
A&=-\Phi(r)\,dt+Q_m\cos\theta\,d\phi.\label{A_gen}
\end{align}
The two-form \eqref{B_gen} is the most general $SO(3)$-invariant two-form; in particular, spherical symmetry does \emph{not} force the angular component $W$ to vanish. (The first version stated the opposite below its Eq.~(24); that statement was incorrect.) For this configuration
\begin{equation}
B^2=-\frac{2E^2}{ah}+\frac{2W^2}{c^2},\qquad H^2=\frac{6W'^2}{c^2h},\qquad
\mathcal S=\frac12\Big(\frac{Q_m^2}{c^2}-\frac{\Phi'^2}{ah}\Big),\qquad \mathcal P=\frac{Q_m\Phi'}{c\sqrt{ah}},
\label{invariants}
\end{equation}
so that $\sqrt{\mathcal S^2+\mathcal P^2}=\frac12(Q_m^2/c^2+\Phi'^2/ah)$ exactly and
\begin{equation}
\LMM=\frac{e^{\gamma}}{2}\frac{\Phi'^2}{ah}-\frac{e^{-\gamma}}{2}\frac{Q_m^2}{c^2}.
\label{LMMred}
\end{equation}
In the static sector, ModMax therefore acts as Maxwell theory with electric and magnetic couplings rescaled by $e^{\gamma}$ and $e^{-\gamma}$; this is the origin of the factor $e^{-\gamma}$ in front of both charges in the ModMax metric~\cite{Flores2021}. The two tensor couplings give
\begin{equation}
B^{\mu\alpha}B^{\nu}{}_{\alpha}F_{\mu\beta}F_{\nu}{}^{\beta}=\frac{2E^2\Phi'^2}{a^2h^2}+\frac{2Q_m^2W^2}{c^4},\qquad
\big(B_{\alpha\beta}F^{\alpha\beta}\big)^2=\Big(\frac{2E\Phi'}{ah}+\frac{2Q_mW}{c^2}\Big)^2.
\label{BBFF}
\end{equation}
These two expressions differ in an important way. The first is even in $W$. The second contains the cross term $8EQ_m\Phi'W/(ahc^2)$, which is linear in $W$ and nonzero whenever both charges are present.

\subsection{Reduced field equations}

By the principle of symmetric criticality, which holds for static, spherically symmetric configurations, the field equations restricted to the ansatz \eqref{metric_gen}--\eqref{A_gen} follow from the reduced Lagrangian $L_{\rm red}=\sqrt{-g}\,\mathcal L/\sin\theta$. This Lagrangian is given explicitly in Appendix~\ref{app:reduced}. Its Euler--Lagrange equations for $(a,h,c,E,W,\Phi)$ are combinations of the $tt$, $rr$ and $\theta\theta$ components of Eq.~\eqref{EinsteinEq}, the $tr$ and $\theta\phi$ components of Eq.~\eqref{KReq}, and Eq.~\eqref{Maxwell}. We consider the vacuum branch $X=0$, $V=V'=0$, write $\ell\equiv\xi_2b^2/2$, and set $c=r^2$.

\emph{(a) Angular KR component.} The $W$-equation evaluated at $W=0$ vanishes identically for the action \eqref{Main_Action}. The truncation $W=0$ is therefore consistent, and it follows from the field equations rather than from symmetry. If the coupling $\eta_1BBFF$ is replaced by $\eta_3(B_{\alpha\beta}F^{\alpha\beta})^2$, the $W$-equation at $W=0$ becomes
\begin{equation}
\frac{\delta L_{\rm red}}{\delta W}\Big|_{W=0}=\frac{4\sqrt2\,b\,\eta_3\,Q_m\,q}{r^4}\neq0\qquad(\Phi=q/r),
\label{Weq_BF}
\end{equation}
so a dyonic configuration must then have $W\neq0$. This is the situation for the coupling used in Ref.~\cite{LinLiuLiu2026}, whose $b_{tr}$-only background satisfies the Einstein equations but not the $\theta\phi$ component of the KR equation.

\emph{(b) Gauge choice.} Write $a=f$ and $h=s^2/f$. The fixed norm $X=0$ then gives $E=b\,s/\sqrt2$. The difference between the $a$- and $h$-equations reduces to $2(1-\ell)(1-2\ell)\,r^3f\,s^2\,s'=0$, so $s'=0$ for $\ell\neq\tfrac12,1$, and $s=1$ after rescaling $t$. The KR profile is then the constant $E=b/\sqrt2$ of Refs.~\cite{StaticSphericalKR2023,ElectricKR2024}.

\emph{(c) Maxwell equation.} The $\Phi$-equation is $\big[(1-\ell)e^{\gamma}r^2\Phi'\big]'=0$ once the couplings take the values \eqref{couplings} below. For general couplings the prefactor is $4(1-\eta b^2)e^{\gamma}-2\eta_1b^2$, which is a constant. Hence $\Phi=q/r$.

\emph{(d) Remaining equations.} For $f=A-2M/r+C/r^2$ and $\Phi=q/r$, and with the potential written as $V'=\lambda$ to keep track of a possible multiplier, the remaining equations reduce to three algebraic conditions:
\begin{align}
&A=\frac1{1-\ell},\label{condA}\\
&(1-\ell)\,C=(1-\eta b^2)\big(q^2e^{\gamma}+Q_m^2e^{-\gamma}\big)-\frac{\eta_1b^2}{2}q^2,\label{condC}\\
&\lambda\,b^2r^4=-2\ell C-2\eta b^2Q_m^2e^{-\gamma}+\big(2\eta b^2e^{\gamma}+\eta_1b^2\big)q^2.\label{condKR}
\end{align}
Equation \eqref{condC} is the $\theta\theta$ equation, and Eq.~\eqref{condKR} is the $tr$ component of the KR equation. On the vacuum of a smooth potential $\lambda=0$.

\subsection{Why the trace coupling alone fails}\label{sec:failure}

With $\eta_1=0$ and $\lambda=0$, Eqs.~\eqref{condC} and \eqref{condKR} must hold for all $q$ and $Q_m$. The $q^2$ terms require $\eta b^2=\ell$, which is the electric condition of Ref.~\cite{Sekhmani2025Phantom}, written $\eta=\ell/(2b^2)$ in the convention of the first version. The $Q_m^2$ terms require $\eta b^2=-\ell/(1-2\ell)$. The two conditions are compatible only if $\ell=0$. Hence:
\begin{itemize}
\item In the theory used in the first version, no dyonic solution with $\ell Q_m\neq0$ exists in the ansatz \eqref{metric_gen}--\eqref{A_gen} with $W=0$. This confirms the referees' objection.
\item With $\eta b^2=\ell$, Eq.~\eqref{condC} gives $C=q^2e^{\gamma}+Q_m^2e^{-\gamma}$, which is the metric of the first version. Equation~\eqref{condKR} then needs $\lambda=-4\ell Q_m^2e^{-\gamma}/(b^2r^4)\neq0$. That metric is therefore an exact solution only if the smooth potential is replaced by a Lagrange-multiplier potential $V=\lambda X$ (as considered in Ref.~\cite{StaticSphericalKR2023} in the presence of a cosmological constant), with this particular $r$-dependent multiplier. The ``residual'' of the first version, $-4\ell Q_m^2e^{-\gamma}/r^4$, is exactly $b^2\lambda$.
\end{itemize}
We do not use the Lagrange-multiplier option, because Lagrange-multiplier potentials raise stability questions~\cite{Bluhm_2008}. Instead we look for a theory in which the smooth-potential vacuum supports both charges.

\subsection{Exact dyonic solution}\label{sec:solution}

With both couplings, the $Q_m^2$ terms of Eqs.~\eqref{condC}--\eqref{condKR} again fix $\eta$, and the $q^2$ terms fix $\eta_1$:
\begin{equation}
\eta\,b^2=-\frac{\ell}{1-2\ell},\qquad \eta_1\,b^2=\frac{4\ell(1-\ell)}{1-2\ell}\,e^{\gamma}.
\label{couplings}
\end{equation}
With these values, Eqs.~\eqref{condC}--\eqref{condKR} hold for all $q$ and $Q_m$, with $\lambda=0$. The $\theta\theta$ equation becomes $(1-2\ell)\,e^{\gamma}\,r^2\,(r^2f')'=2Q_m^2+2(1-2\ell)e^{2\gamma}q^2$, and the KR equation is proportional to it. Its general solution is $f=c_1-2M/r+C/r^2$, and the $tt$ equation then fixes $c_1=1/(1-\ell)$. Expressing $q$ through the conserved charge \eqref{charges}, $Q_e=r^2\mathcal G^{rt}$ gives $q=Q_ee^{-\gamma}/(1-\ell)$. The result is
\begin{equation}
\boxed{\;f(r)=\frac{1}{1-\ell}-\frac{2M}{r}+\frac{e^{-\gamma}}{r^2}\left(\frac{Q_e^2}{(1-\ell)^2}+\frac{Q_m^2}{1-2\ell}\right),\qquad
\Phi(r)=\frac{Q_e\,e^{-\gamma}}{(1-\ell)\,r},\qquad B=\frac{b}{\sqrt2}\,dt\wedge dr\;}
\label{function}
\end{equation}
with $ds^2=-f\,dt^2+dr^2/f+r^2d\Omega^2$ and $A=-\Phi\,dt+Q_m\cos\theta\,d\phi$. Within the ansatz \eqref{metric_gen}--\eqref{A_gen} with $W=0$, Eq.~\eqref{function} is the general solution: $s'=0$, $\Phi=q/r$ and the second-order equation for $f$ leave only the integration constants $M$, $Q_e$ and the gauge constant in $\Phi$. The magnetic charge $Q_m$ enters through the Bianchi identity, and $\ell<\tfrac12$ is required. The dual (magnetic) potential, defined by $(\star\mathcal G)_{tr}=\psi'$, is
\begin{equation}
\psi(r)=\frac{(1-\ell)\,e^{-\gamma}\,Q_m}{(1-2\ell)\,r}.
\label{psi}
\end{equation}

\emph{Comments.} (1) The two charge terms in Eq.~\eqref{function} differ in their $\ell$-dependence. The ratio of the coefficients is $(1-\ell)^2/(1-2\ell)=1+\ell^2/(1-2\ell)$, so at the observationally allowed values of $\ell$ the two charges enter almost symmetrically. The difference starts at $O(\ell^2)$. (2) The conditions \eqref{couplings} relate the couplings to $\ell$ and $\gamma$, just as $\eta=\ell/(2b^2)$ does in the electric solutions~\cite{ElectricKR2024,Sekhmani2025Phantom}. The $e^{\gamma}$ in $\eta_1$ reflects the fact that the electric ModMax coupling is rescaled by $e^{\gamma}$, Eq.~\eqref{LMMred}. (3) The constant $M$ is the coefficient of $1/r$. Since $f\to1/(1-\ell)$ at infinity, $\partial_t$ is not unit normalized there; this has to be taken into account when $T$ or $\omega$ are compared with measurements at infinity (Secs.~\ref{sec:thermo}, \ref{sec:qnm}).

\subsection{Limits and comparison with the literature}\label{sec:limits}

\begin{itemize}
\item $\ell\to0$: $f\to1-2M/r+e^{-\gamma}(Q_e^2+Q_m^2)/r^2$, the dyonic ModMax black hole~\cite{Flores2021}.
\item $\gamma\to0$: $f\to\frac1{1-\ell}-\frac{2M}{r}+\frac{Q_e^2}{(1-\ell)^2r^2}+\frac{Q_m^2}{(1-2\ell)r^2}$. This coincides with the metric of Ref.~\cite{LinLiuLiu2026}. Their couplings $(\gamma_1,\gamma_2)$ satisfy $\gamma_2b^2=\eta b^2$ and $2\gamma_1=\eta_1$, so on the $W=0$ background the two theories give identical Einstein equations. However, only the $W$-even coupling used here also satisfies the $\theta\phi$ KR equation, Eq.~\eqref{Weq_BF}.
\item $Q_m=0$: $f\to\frac1{1-\ell}-\frac{2M}{r}+\frac{e^{-\gamma}Q_e^2}{(1-\ell)^2r^2}$, the electric KR--ModMax metric~\cite{Sekhmani2025Phantom}. For $Q_m=0$ the electric sector admits a one-parameter family of couplings ($\eta b^2=\ell$, $\eta_1=0$ is one member); the magnetic charge selects \eqref{couplings}.
\item $Q_e=Q_m=0$: $f\to1/(1-\ell)-2M/r$, the KR Schwarzschild-like black hole~\cite{StaticSphericalKR2023}.
\end{itemize}
The dyonic metric of Ref.~\cite{AhmedSilva2026} (without the cloud of strings) has $Q_m^2/(1-\ell)^2$ in place of $Q_m^2/(1-2\ell)$. By Eqs.~\eqref{condC}--\eqref{condKR}, that form is not a solution of the class of theories \eqref{Main_Action}--\eqref{Lm} with a smooth potential. Since no action is given in Ref.~\cite{AhmedSilva2026}, a more direct comparison is not possible.

\subsection{Verification}\label{sec:verification}

The solution \eqref{function} was checked in two independent ways.
\begin{enumerate}
\item \emph{Reduced action.} The Euler--Lagrange equations of $L_{\rm red}$ (Appendix~\ref{app:reduced}) for all seven functions $(a,h,c,E,W,\Phi,\lambda)$ were derived with SymPy. They vanish identically on Eq.~\eqref{function}, and their general solution was obtained with \texttt{dsolve}.
\item \emph{Covariant equations.} All ten components of Eq.~\eqref{EinsteinEq}, all six components of Eq.~\eqref{KReq} and Eq.~\eqref{Maxwell} were evaluated directly for the metric \eqref{function}. $T^{\rm KR}$ was computed from Eq.~\eqref{TKR}, and $T^{\rm m}$ and the KR source were computed by brute-force differentiation of $\Lm$ with respect to a general symmetric $g^{\mu\nu}$ and a general antisymmetric $B_{\mu\nu}$. The closed forms \eqref{Tm}--\eqref{Maxwell} were compared with these brute-force derivatives. The checks were done in exact rational arithmetic (with $e^\gamma=6/5$) for $\ell=3/20$ and $\ell=1/4$ at two spacetime points each. Every residual is exactly zero, and the Gauss law gives $r^2\mathcal G^{rt}=Q_e$.
\end{enumerate}
As negative controls, the same code applied to the metric of the first version ($\eta b^2=\ell$, $\eta_1=0$, $\lambda=0$) gives nonzero residuals in the $tt$ and $rr$ Einstein equations and in the $tr$ component of the KR equation. Applied to the $(B_{\alpha\beta}F^{\alpha\beta})^2$ coupling, it gives a nonzero $\theta\phi$ KR component. All scripts are provided with the manuscript.

%=====================================================================
\section{Horizons and extremality}\label{sec:horizons}
%=====================================================================

\begin{figure}[h]
\centering
\includegraphics[width=0.98\linewidth]{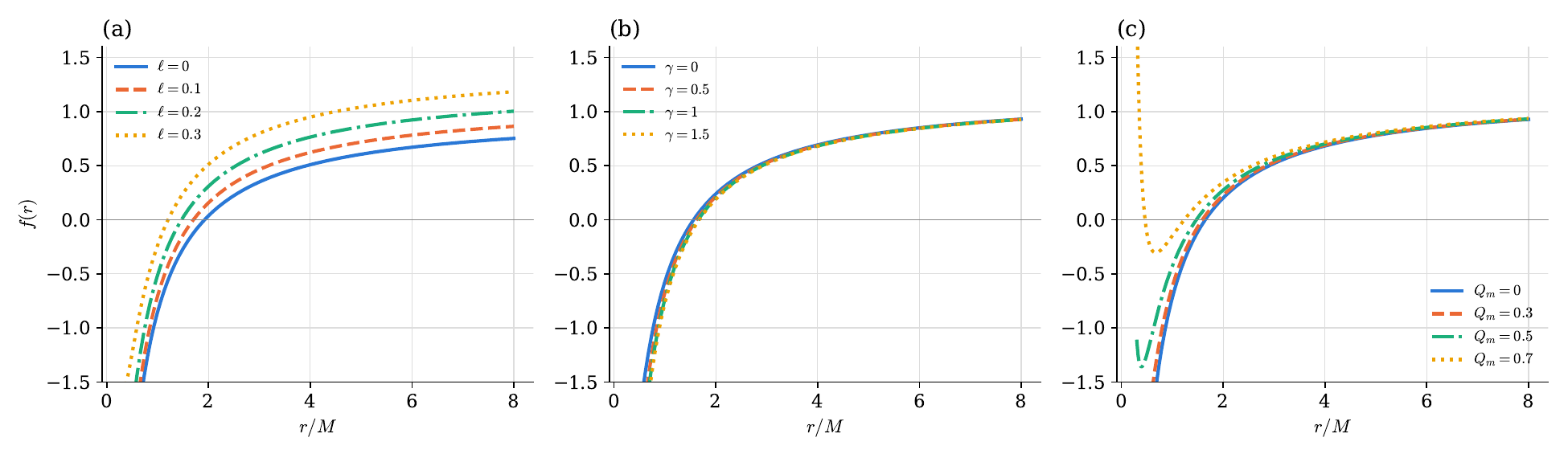}
\caption{Metric function \eqref{function} for $M=1$. Reference values $\ell=0.15$, $\gamma=0.2$, $Q_e=Q_m=0.3$; in each panel one parameter is varied: (a) $\ell$, (b) $\gamma$, (c) $Q_m$. Increasing $\ell$ raises the asymptotic value $f(\infty)=1/(1-\ell)$ and moves the outer horizon inward. Increasing $\gamma$ weakens the charge term $B/r^2$.}
\label{fig:fr}
\end{figure}

\begin{figure}[h]
\centering
\includegraphics[width=0.72\linewidth]{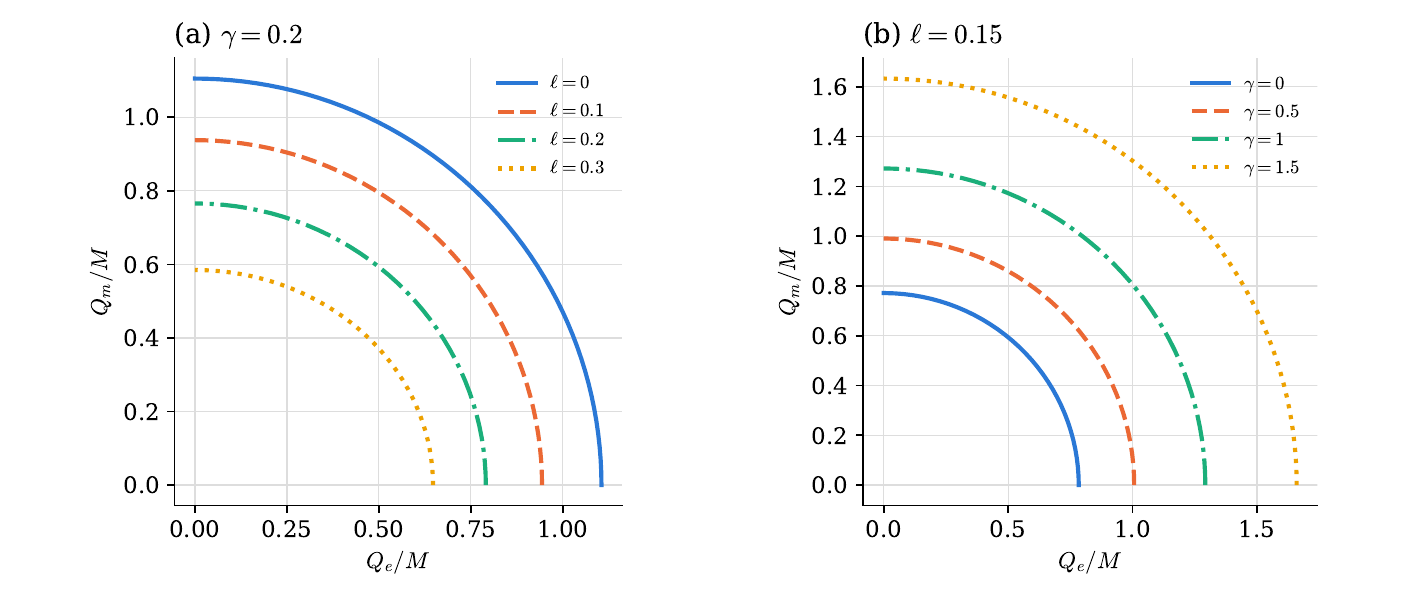}
\caption{Extremal curves, Eq.~\eqref{ellipse}, in the $(Q_e,Q_m)$ plane for $M=1$. Black holes exist inside each curve. (a) Different $\ell$ at $\gamma=0.2$: the electric semi-axis $(1-\ell)^{3/2}e^{\gamma/2}$ decreases faster than the magnetic one $[(1-\ell)(1-2\ell)]^{1/2}e^{\gamma/2}$. (b) Different $\gamma$ at $\ell=0.15$: the region grows as $e^{\gamma/2}$.}
\label{fig:extremal}
\end{figure}

\begin{figure}[h]
\centering
\includegraphics[width=0.98\linewidth]{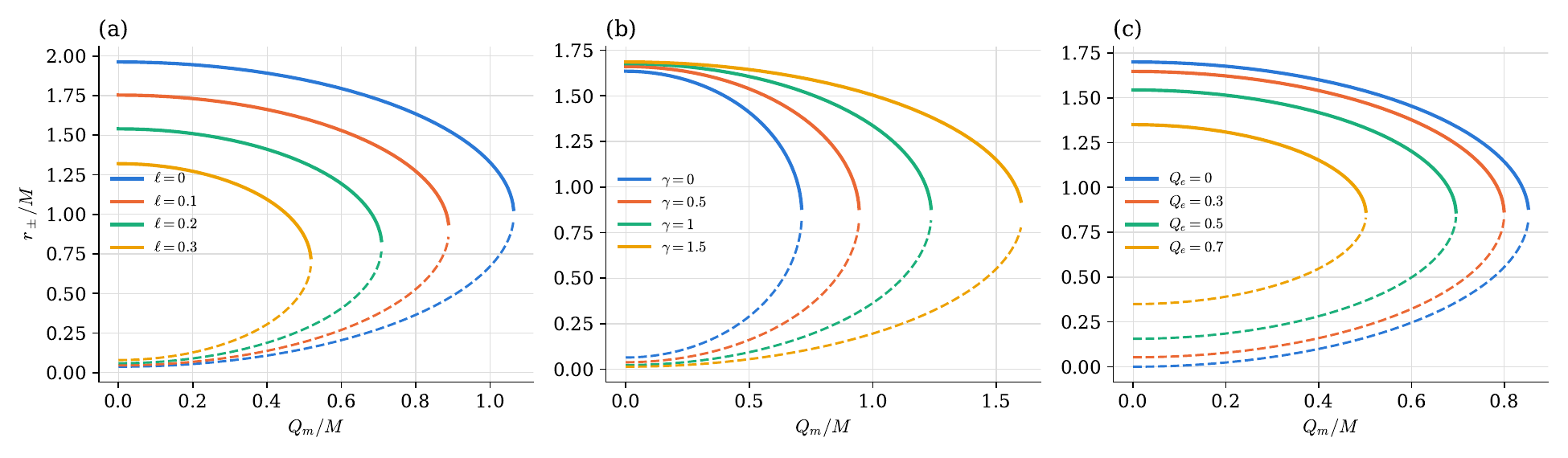}
\caption{Horizons $r_+$ (solid) and $r_-$ (dashed) as functions of $Q_m$ for $M=1$. (a) Different $\ell$ at $\gamma=0.2$, $Q_e=0.3$; (b) different $\gamma$ at $\ell=0.15$, $Q_e=0.3$; (c) different $Q_e$ at $\ell=0.15$, $\gamma=0.2$. Each pair of curves ends where the two horizons merge at extremality.}
\label{fig:horizons}
\end{figure}

We write
\begin{equation}
f(r)=A-\frac{2M}{r}+\frac{B}{r^2},\qquad A=\frac{1}{1-\ell},\qquad B=e^{-\gamma}\left(\frac{Q_e^2}{(1-\ell)^2}+\frac{Q_m^2}{1-2\ell}\right).
\label{AB}
\end{equation}
The horizons are
\begin{equation}
r_\pm=\frac{M\pm\sqrt{M^2-AB}}{A}.
\end{equation}
A black hole exists for $M^2\ge AB$, and the extremal case $M^2=AB$ has $r_{\rm ext}=\sqrt{B/A}$. In the plane of the charges, the extremality condition is the ellipse
\begin{equation}
\frac{Q_e^2}{(1-\ell)^2}+\frac{Q_m^2}{1-2\ell}=(1-\ell)\,e^{\gamma}M^2,
\label{ellipse}
\end{equation}
with semi-axes $Q_e^{\max}=(1-\ell)^{3/2}e^{\gamma/2}M$ and $Q_m^{\max}=[(1-\ell)(1-2\ell)]^{1/2}e^{\gamma/2}M$ (Fig.~\ref{fig:extremal}). At $\ell=0$ it becomes the circle $Q_e^2+Q_m^2=e^{\gamma}M^2$ of the ModMax black hole. Lorentz violation shrinks the region of allowed charges and makes it slightly elliptic. The ModMax parameter enlarges it by the factor $e^{\gamma/2}$, because $\gamma$ screens both charges. For the reference values $M=1$, $\ell=0.15$, $\gamma=0.2$, $Q_e=Q_m=0.3$ we find $B=0.2073$, $r_+=1.5891$ and $r_-=0.1109$. Figure~\ref{fig:fr} shows $f(r)$, and Fig.~\ref{fig:horizons} shows $r_\pm$ as functions of $Q_m$.

%=====================================================================
\section{Thermodynamics}\label{sec:thermo}
%=====================================================================

The surface gravity of $\partial_t$ gives the Hawking temperature~\cite{Hawking1975}. Using $2M=Ar_++B/r_+$,
\begin{equation}
T_H=\frac{f'(r_+)}{4\pi}=\frac{Ar_+^2-B}{4\pi r_+^3},\qquad S=\pi r_+^2,
\label{THawking}
\end{equation}
where $S$ is the Bekenstein--Hawking entropy~\cite{Bekenstein1973}. Because $f(\infty)=A\neq1$, the time of a static observer far away is $\tau=\sqrt A\,t$, and the temperature measured with that clock is $T_\infty=T_H/\sqrt A=\sqrt{1-\ell}\,T_H$. Below we use $T_H$, the temperature associated with $\partial_t$. With $M(r_+,Q_e,Q_m)=(Ar_+^2+B)/(2r_+)$ we find
\begin{equation}
dM=T_H\,dS+\Phi_e\,dQ_e+\Phi_m\,dQ_m+\mathcal A_\ell\,d\ell+\mathcal A_\gamma\,d\gamma,
\label{firstlaw}
\end{equation}
\begin{equation}
\Phi_e=\frac{\partial M}{\partial Q_e}=\frac{Q_ee^{-\gamma}}{(1-\ell)^2r_+}=\frac{\Phi(r_+)}{1-\ell},\qquad
\Phi_m=\frac{\partial M}{\partial Q_m}=\frac{Q_me^{-\gamma}}{(1-2\ell)r_+}=\frac{\psi(r_+)}{1-\ell},\qquad
\mathcal A_\gamma=-\frac{B}{2r_+},
\label{potentials}
\end{equation}
with
\begin{equation}
\mathcal A_\ell=\frac{\partial M}{\partial\ell}=\frac{r_+}{2(1-\ell)^2}+\frac{e^{-\gamma}}{r_+}\left(\frac{Q_e^2}{(1-\ell)^3}+\frac{Q_m^2}{(1-2\ell)^2}\right).
\end{equation}
Both conjugate potentials are the horizon values of the electric potential $\Phi$ and of the dual potential $\psi$ [Eq.~\eqref{psi}], multiplied by the same factor $A=1/(1-\ell)$. The common factor reflects the non-unit normalization of $\partial_t$ at infinity; the first law holds exactly in either form. Since $M$ is homogeneous of degree one in $(r_+,Q_e,Q_m)$ at fixed dimensionless $(\ell,\gamma)$, Euler's theorem gives the Smarr relation
\begin{equation}
M=2T_HS+\Phi_eQ_e+\Phi_mQ_m.
\label{smarr}
\end{equation}
The heat capacity at fixed charges is
\begin{equation}
C_Q=\left(\frac{\partial M}{\partial T_H}\right)_{Q_e,Q_m}=\frac{2\pi r_+^2\left(Ar_+^2-B\right)}{3B-Ar_+^2}.
\label{heat_capacity_eq}
\end{equation}
It diverges at the Davies point $r_D=\sqrt{3B/A}=\sqrt3\,r_{\rm ext}$. Near-extremal black holes ($r_{\rm ext}<r_+<r_D$) have $C_Q>0$ and are locally stable; large black holes ($r_+>r_D$) have $C_Q<0$. This is the pattern of the asymptotically flat RN black hole. The ratio $r_D/r_{\rm ext}=\sqrt3$ does not depend on the parameters, so $\ell$, $\gamma$ and the charges only move the transition through $B/A=(1-\ell)B$. For the reference values $r_{\rm ext}=0.420$ and $r_D=0.727$; at $\ell=0$ (same charges and $\gamma$) $r_D=0.665$. Equations~\eqref{THawking}--\eqref{heat_capacity_eq} were checked symbolically.

\begin{figure}[h]
\centering
\includegraphics[width=0.98\linewidth]{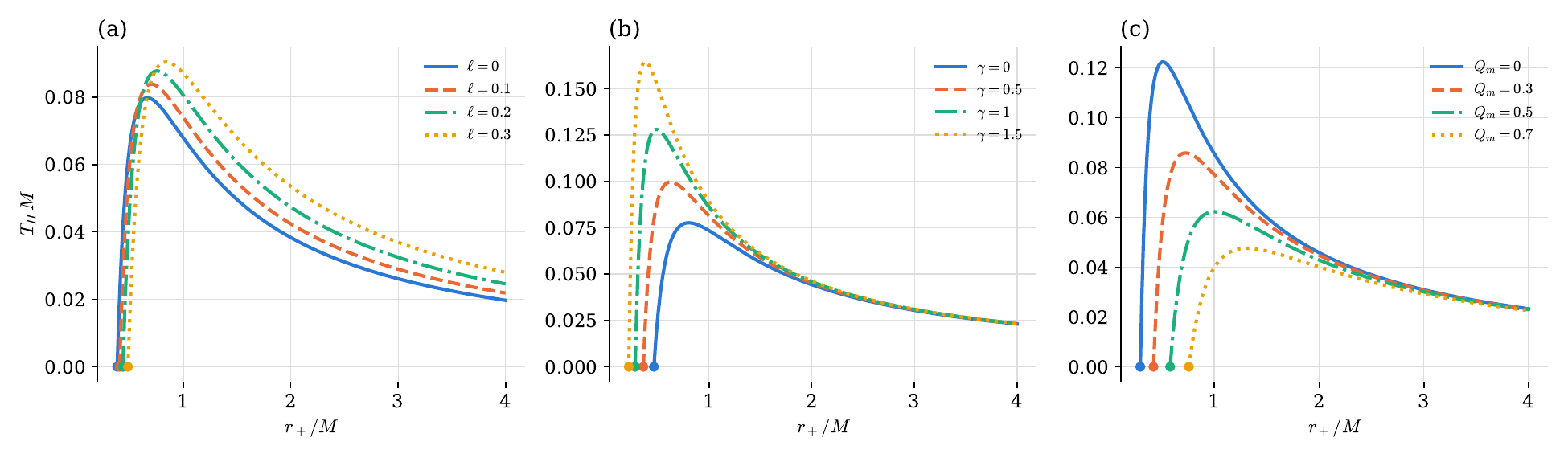}
\caption{Hawking temperature \eqref{THawking} against $r_+$ for $M=1$; dots mark extremality. Reference values and panels as in Fig.~\ref{fig:fr}.}
\label{fig:temperature}
\end{figure}

\begin{figure}[h]
\centering
\includegraphics[width=0.98\linewidth]{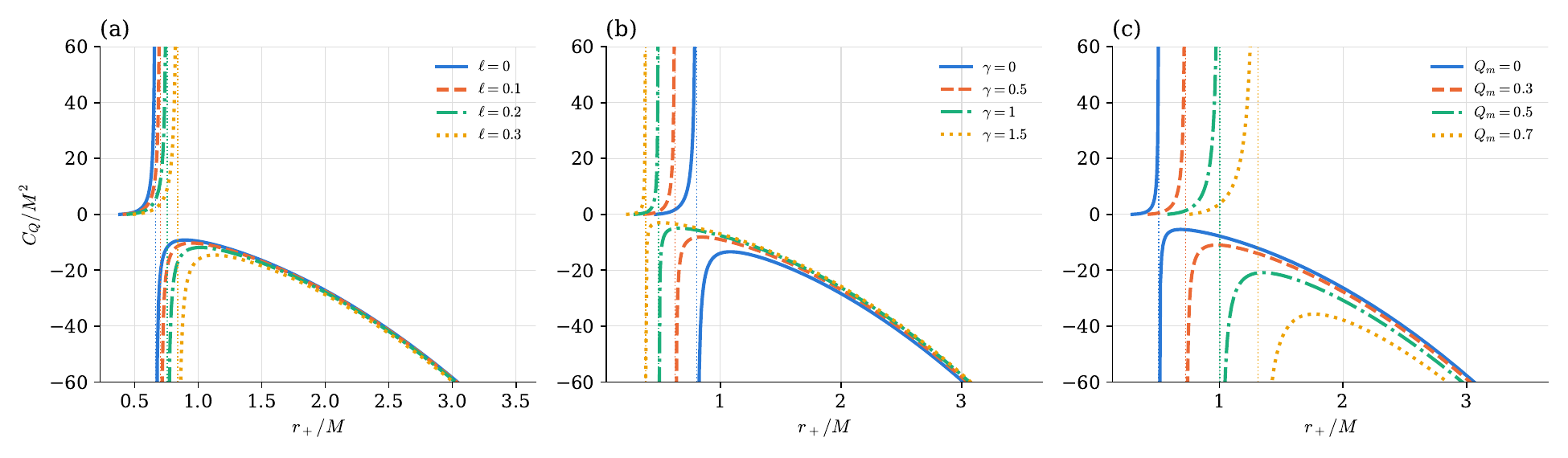}
\caption{Heat capacity \eqref{heat_capacity_eq}. Vertical dotted lines mark the Davies point $r_D=\sqrt{3B/A}$. The branch $r_{\rm ext}<r_+<r_D$ has $C_Q>0$ and the branch $r_+>r_D$ has $C_Q<0$. Reference values and panels as in Fig.~\ref{fig:fr}.}
\label{fig:heatcap}
\end{figure}

Figure~\ref{fig:temperature} shows $T_H(r_+)$. The temperature vanishes at extremality, reaches a maximum, and decreases as $T_H\simeq1/[4\pi(1-\ell)r_+]$ for large $r_+$. Figure~\ref{fig:heatcap} shows $C_Q$. Increasing $\ell$ or $Q_m$ moves $r_D$ outward, and increasing $\gamma$ moves it inward.

%=====================================================================
\section{Curvature invariants and effective energy conditions}\label{sec:energyconditions}
%=====================================================================

For $f=A-2M/r+B/r^2$,
\begin{equation}
R=-\frac{2\ell}{(1-\ell)\,r^2},\qquad
K=R_{\mu\nu\rho\sigma}R^{\mu\nu\rho\sigma}=f''^2+\frac{4f'^2}{r^2}+\frac{4(1-f)^2}{r^4}.
\end{equation}
The Ricci scalar does not depend on the charges, because the ModMax stress tensor is traceless. It vanishes for $\ell=0$. The Kretschmann scalar diverges as $r\to0$; this singularity is hidden behind $r_+$ for $M^2>AB$. At large $r$, $K\to4\ell^2/[(1-\ell)^2r^4]$, a remnant of the solid-angle deficit produced by the KR background.

\begin{figure}[h]
\centering
\includegraphics[width=0.98\linewidth]{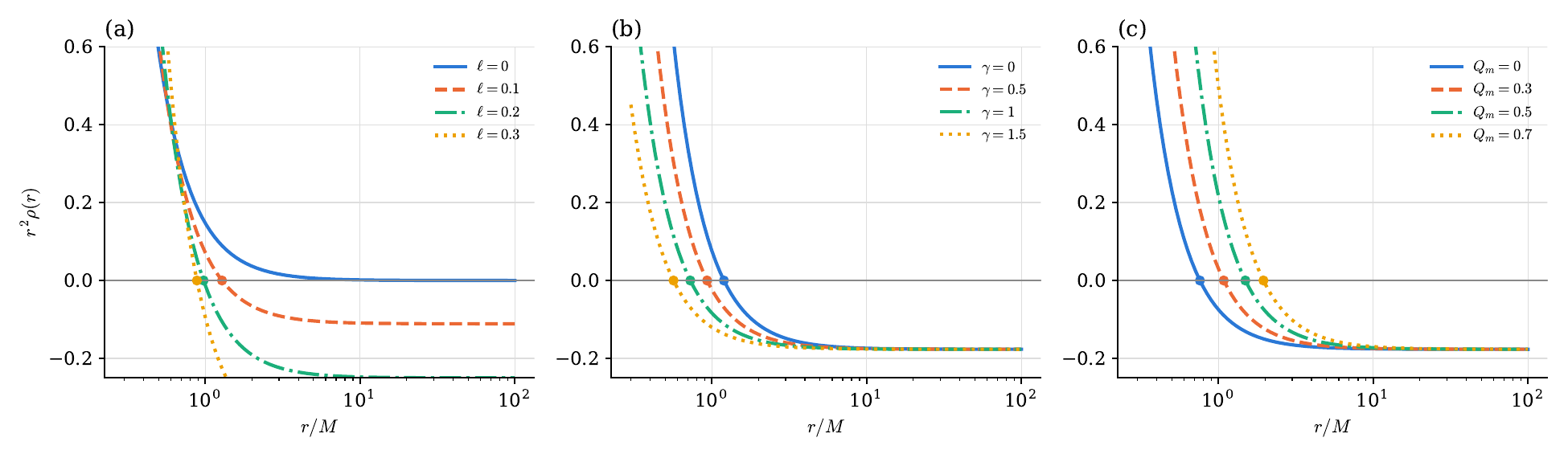}
\caption{Effective energy density, plotted as $r^2\rho(r)$ on a logarithmic $r$ axis; dots mark $r_w$, where $\rho=0$. Reference values and panels as in Fig.~\ref{fig:fr}. For $\ell=0$, $\rho=B/r^4>0$ everywhere.}
\label{fig:energy}
\end{figure}

We interpret the Einstein tensor as an effective anisotropic fluid, $\rho=-G^t{}_t$, $p_r=G^r{}_r$, $p_t=G^\theta{}_\theta$, and find
\begin{equation}
\rho=\frac{B}{r^4}-\frac{\ell}{(1-\ell)r^2},\qquad p_r=-\rho,\qquad p_t=\frac{B}{r^4}.
\end{equation}
Because the solution is exact, this effective fluid is the total source $T^{\rm KR}+T^{\rm m}$ of Eq.~\eqref{EinsteinEq}. The radial null combination $\rho+p_r$ vanishes. The weak energy condition $\rho\ge0$ fails for $r>r_w=\sqrt{B(1-\ell)/\ell}$, and the tangential null condition $\rho+p_t\ge0$ fails for $r>\sqrt2\,r_w$, whenever $\ell>0$. The negative contribution $-\ell/[(1-\ell)r^2]$ is present even in the neutral case~\cite{Lessa2020,GlobalMonopoleKR2025}; the charges push the violation outward. For the reference values $r_w=1.084$, which lies inside the outer horizon $r_+=1.589$. Figure~\ref{fig:energy} shows $r^2\rho$.

%=====================================================================
\section{Photon sphere and shadow}\label{sec:shadow}
%=====================================================================

\begin{figure}[h]
\centering
\includegraphics[width=0.98\linewidth]{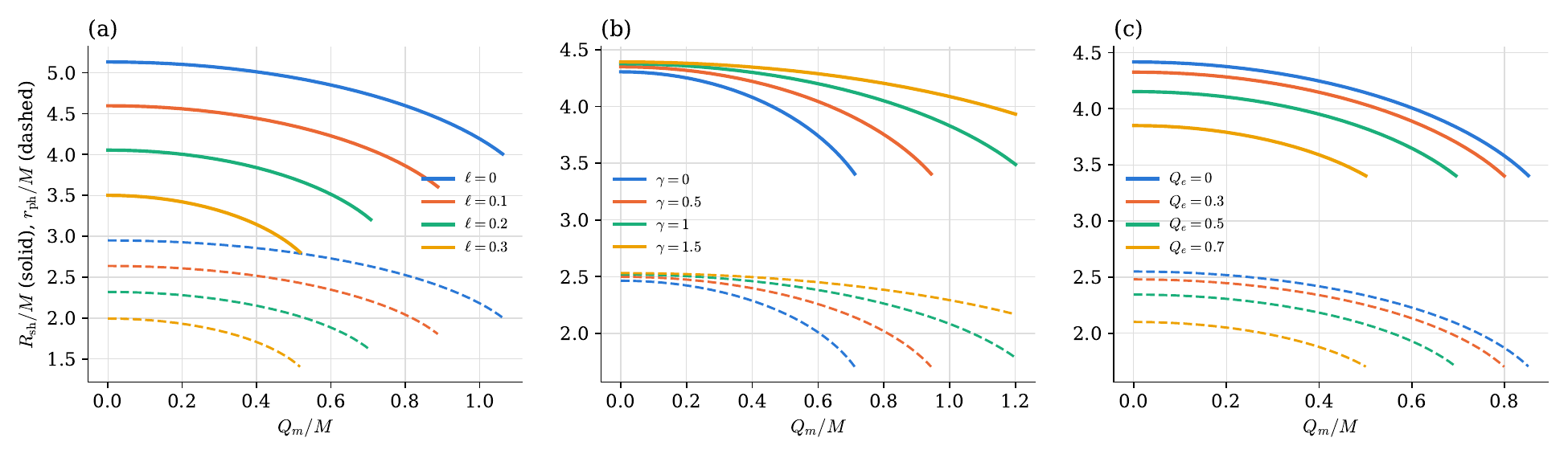}
\caption{Shadow radius $R_{\rm sh}$ [Eq.~\eqref{shadow_corrected}, solid] and photon-sphere radius $r_{\rm ph}$ (dashed) against $Q_m$ for $M=1$. Panels as in Fig.~\ref{fig:horizons}.}
\label{fig:shadow}
\end{figure}

Circular null orbits satisfy $2f=rf'$, that is $Ar^2-3Mr+2B=0$, so
\begin{equation}
r_{\rm ph}=\frac{3M+\sqrt{9M^2-8AB}}{2A}.
\end{equation}
For a static observer at areal radius $r_O$, the angular radius $\alpha_{\rm sh}$ of the shadow satisfies $\sin\alpha_{\rm sh}=\big[r_{\rm ph}/\sqrt{f(r_{\rm ph})}\big]\sqrt{f(r_O)}/r_O$~\cite{Perlick2004}. For $r_O\to\infty$ the shadow radius $R_{\rm sh}\equiv\lim r_O\sin\alpha_{\rm sh}$ is
\begin{equation}
R_{\rm sh}=\sqrt A\,\frac{r_{\rm ph}}{\sqrt{f(r_{\rm ph})}}=\frac{r_{\rm ph}}{\sqrt{(1-\ell)f(r_{\rm ph})}}.
\label{shadow_corrected}
\end{equation}
The factor $\sqrt A$ appears because $f(\infty)\neq1$. For $M=1$, $\ell=0.1$, $\gamma=0.2$, $Q_e=0.3$ we find $R_{\rm sh}=4.596$, $4.511$ and $4.349$ for $Q_m=0$, $0.3$ and $0.5$ ($r_{\rm ph}=2.638$, $2.572$ and $2.445$). The magnetic charge thus reduces the shadow by $1.9\%$ and $5.4\%$. Figure~\ref{fig:shadow} shows that $R_{\rm sh}$ decreases with $\ell$, with $Q_m$ and with $Q_e$, and increases with $\gamma$.

%=====================================================================
\section{Scalar quasinormal modes}\label{sec:qnm}
%=====================================================================

A massless test scalar $\Box\Psi=0$, with $\Psi=e^{-i\omega t}Y_{lm}(\theta,\phi)\,u(r)/r$, obeys
\begin{equation}
\frac{d^2u}{dr_*^2}+\big[\omega^2-V_l(r)\big]u=0,\qquad V_l=f\left[\frac{l(l+1)}{r^2}+\frac{f'}{r}\right],\qquad dr_*=\frac{dr}{f}.
\label{RW}
\end{equation}
Quasinormal modes are solutions that are ingoing at the horizon and outgoing at infinity.

\emph{Method.} We compute them with a Chebyshev pseudo-spectral method in the spirit of Refs.~\cite{Leaver1985,Jansen2017}. We write $u=e^{i\omega r_*}(1-r_+/r)^{-i\omega/\kappa}\,y(z)$, where $z=r_+/r\in[0,1]$ and $\kappa=f'(r_+)/2$. This factor contains the exact boundary behaviour at both ends, so the quasinormal modes correspond to solutions $y$ that are regular on $[0,1]$. Collocation on $N+1$ Gauss--Lobatto points turns Eq.~\eqref{RW} into a quadratic eigenvalue problem in $\omega$, which we solve by linearization. A mode is accepted when it agrees between $N=50$ and $N=70$ to better than $10^{-6}$; the actual differences are $\lesssim10^{-9}$. As an independent check we also use the third-order WKB formula of Iyer and Will~\cite{IyerWill1987}.

\emph{Benchmark.} For Schwarzschild ($\ell=\gamma=Q_e=Q_m=0$, $l=2$, $n=0$) the spectral method gives $M\omega=0.483644-0.096759\,i$, the known value $0.48364-0.09676\,i$~\cite{KonoplyaZhidenko2011}. Third-order WKB gives $0.483211-0.096805\,i$, which is the Iyer--Will value $0.4832-0.0968\,i$~\cite{IyerWill1987}. The first version quoted $0.381-0.127i$ for the third-order result; that number came from an error in our WKB code and is withdrawn. For $l=1$ the spectral method gives $0.292936-0.097660\,i$.

\emph{Scaling check.} With $f=A\,g(r)$, Eq.~\eqref{RW} maps onto an RN-type problem: $\omega(A,M,B,l)=A\,\omega_{\rm RN}(M/A,B/A;\,L_{\rm eff})$ with $L_{\rm eff}=l(l+1)/A$, which is not an integer. Solving both sides independently for $\ell=0.2$, $\gamma=0.3$, $Q_e=Q_m=0.3$ gives $0.7142424568-0.1533343711\,i$ for both, which agree to $10^{-10}$.

\begin{figure}[h]
\centering
\includegraphics[width=0.98\linewidth]{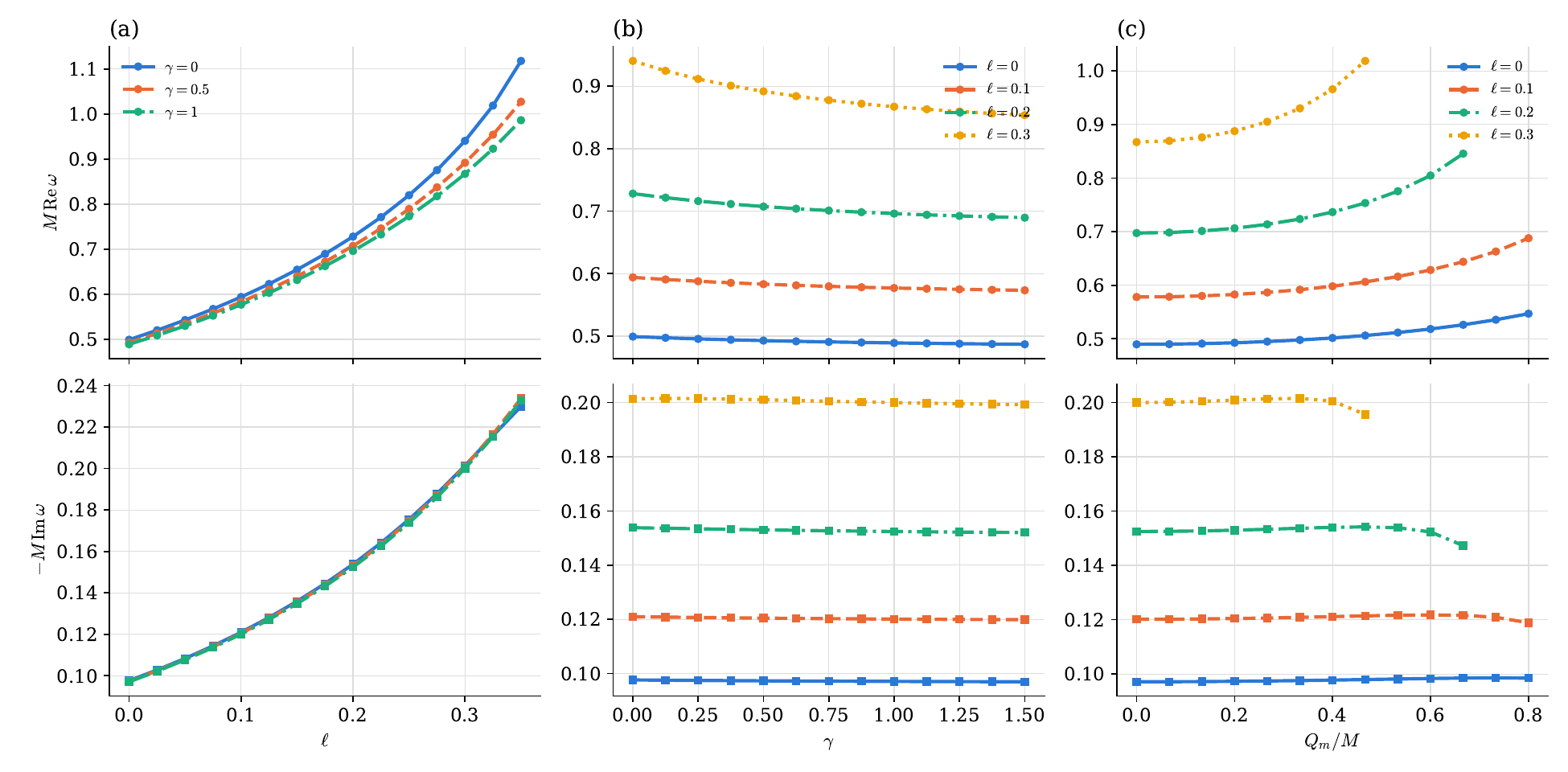}
\caption{Fundamental $l=2$ scalar quasinormal frequency from the spectral method: $M\,{\rm Re}\,\omega$ (top) and $-M\,{\rm Im}\,\omega$ (bottom), for $M=1$, $Q_e=0.3$. (a) Against $\ell$ for three values of $\gamma$ ($Q_m=0.3$); (b) against $\gamma$ for four values of $\ell$ ($Q_m=0.3$); (c) against $Q_m$ for four values of $\ell$ ($\gamma=0.2$). Curves stop close to extremality ($M^2-AB<0.02$).}
\label{fig:qnm}
\end{figure}

\emph{Results.} Table~\ref{tab:qnm} lists the fundamental $l=2$ modes. The two methods agree to about $0.1\%$ in ${\rm Re}\,\omega$ and $0.05\%$ in ${\rm Im}\,\omega$, which is the expected accuracy of third-order WKB at $l=2$. Figure~\ref{fig:qnm} shows the trends. Both $M{\rm Re}\,\omega$ and $-M{\rm Im}\,\omega$ grow quickly with $\ell$. At fixed $M$ the potential barrier becomes higher and narrower, because $f(\infty)$ grows and the photon sphere moves inward. This is consistent with the eikonal relation between quasinormal modes and the photon sphere~\cite{CardosoEikonal2009}. Increasing $\gamma$ lowers ${\rm Re}\,\omega$ slightly, because it weakens the charge term. Increasing $Q_m$ raises ${\rm Re}\,\omega$; the damping rate changes very little until close to extremality, where it decreases. All modes have ${\rm Im}\,\omega<0$, so we find no sign of instability in the scalar sector. The frequencies refer to the coordinate time $t$; a static observer at infinity measures $\omega_\infty=\sqrt{1-\ell}\,\omega$.

\begin{table}[h]
\centering
\caption{Fundamental ($n=0$, $l=2$) scalar quasinormal frequencies $M\omega$ for $M=1$: Chebyshev spectral method ($N=70$, with the difference from $N=50$) and third-order WKB.}
\label{tab:qnm}
\begin{tabular}{cccc|cc|c}
\hline\hline
$\ell$ & $\gamma$ & $Q_e$ & $Q_m$ & $M\omega$ (spectral) & $|\Delta_N|$ & $M\omega$ (WKB3)\\
\hline
0 & 0 & 0 & 0 & $0.483644-0.096759\,i$ & $3\times10^{-10}$ & $0.483211-0.096805\,i$\\
0 & 0 & 0.3 & 0 & $0.491181-0.097219\,i$ & $2\times10^{-10}$ & $0.490758-0.097261\,i$\\
0 & 0 & 0.3 & 0.3 & $0.499259-0.097644\,i$ & $3\times10^{-10}$ & $0.498845-0.097683\,i$\\
0 & 0.3 & 0.3 & 0.3 & $0.494999-0.097429\,i$ & $1\times10^{-10}$ & $0.494581-0.097469\,i$\\
0.1 & 0 & 0.3 & 0 & $0.580331-0.120291\,i$ & $2\times10^{-10}$ & $0.579731-0.120353\,i$\\
0.1 & 0.3 & 0.3 & 0.3 & $0.586818-0.120637\,i$ & $1\times10^{-10}$ & $0.586227-0.120695\,i$\\
0.2 & 0 & 0.3 & 0 & $0.701565-0.152727\,i$ & $6\times10^{-11}$ & $0.700685-0.152820\,i$\\
0.2 & 0.3 & 0.3 & 0.3 & $0.714242-0.153334\,i$ & $1\times10^{-11}$ & $0.713383-0.153417\,i$\\
0.3 & 0.3 & 0.3 & 0.3 & $0.907157-0.201394\,i$ & $5\times10^{-11}$ & $0.905867-0.201496\,i$\\
\hline\hline
\end{tabular}
\end{table}

%=====================================================================
\section{Conclusions}\label{sec:conclusion}
%=====================================================================

We have studied dyonic black holes in Kalb--Ramond gravity sourced by ModMax electrodynamics. We wrote the full covariant field equations and solved them on the most general static, spherically symmetric configuration. Our main results are the following.

\begin{enumerate}
\item With only the trace coupling $\eta B^2\LMM$ and a smooth potential, no dyonic solution with $\ell Q_m\neq0$ exists, because the electric and magnetic sectors require incompatible values of $\eta$. The metric of the first version of this work solves the field equations only with an $r$-dependent Lagrange multiplier, $\lambda=-4\ell Q_m^2e^{-\gamma}/(b^2r^4)$.
\item The angular KR component $W$ allowed by spherical symmetry is sourced by the coupling $(B_{\alpha\beta}F^{\alpha\beta})^2$ when both charges are present, so a $b_{tr}$-only background is not consistent with that coupling.
\item With the $W$-even coupling $\eta_1B^{\mu\alpha}B^{\nu}{}_{\alpha}F_{\mu\beta}F_{\nu}{}^{\beta}$ and the relations \eqref{couplings}, $W=0$ is consistent and Eq.~\eqref{function} solves every field equation exactly, with vanishing potential on shell. It is the unique solution within the static ansatz. Its limits are the ModMax ($\ell=0$), linear-electrodynamics KR ($\gamma=0$), electric KR--ModMax ($Q_m=0$) and KR Schwarzschild-like solutions.
\end{enumerate}

For this solution the extremality region in the $(Q_e,Q_m)$ plane is an ellipse, Eq.~\eqref{ellipse}. The first law and the Smarr relation hold exactly, with conjugate potentials equal to $(1-\ell)^{-1}$ times the horizon values of $\Phi$ and $\psi$. The heat capacity changes sign at $r_D=\sqrt3\,r_{\rm ext}$, separating a stable near-extremal branch from an unstable large branch. The Ricci scalar $R=-2\ell/[(1-\ell)r^2]$ does not depend on the charges, and the effective weak energy condition fails beyond $r_w=\sqrt{B(1-\ell)/\ell}$. The shadow radius decreases with $\ell$ and with both charges and increases with $\gamma$. The scalar quasinormal frequencies, obtained with a spectral method validated on the Schwarzschild spectrum and cross-checked with WKB, increase in both oscillation frequency and damping rate as $\ell$ grows.

Future work could include electromagnetic and gravitational perturbations, which couple to the KR background and to the gauge field; the branch with $W\neq0$ required by the $(B\cdot F)^2$ coupling; rotating generalizations; extended thermodynamics with a cosmological constant~\cite{KubiznakMann2012}; and weak lensing via the Gauss--Bonnet method~\cite{GibbonsWerner2008}.

\appendix
\section{Reduced Lagrangian}\label{app:reduced}

For the configuration \eqref{metric_gen}--\eqref{A_gen}, with $V=\lambda X$ kept general to track the KR norm constraint (for the smooth potential set $\lambda=0$ after variation and impose $X=0$), the reduced Lagrangian $L_{\rm red}=16\pi\sqrt{-g}\,\mathcal L/\sin\theta$ is
\begin{align}
L_{\rm red}={}&\sqrt{ah}\,\Big[2+\frac{c'^2}{2ch}-\frac{2c''}{h}+\frac{c'h'}{h^2}-\frac{a'c'}{ah}-\frac{ca''}{ah}+\frac{ca'h'}{2ah^2}+\frac{ca'^2}{2a^2h}\Big]
-\sqrt{ah}\,\frac{W'^2}{ch}-\lambda\sqrt{ah}\,c\Big(b^2-\frac{2E^2}{ah}+\frac{2W^2}{c^2}\Big)\nonumber\\
&+\xi_2\sqrt{ah}\,\Big[\frac{E^2}{ah}\Big(\frac{c''}{h}-\frac{c'h'}{2h^2}-\frac{c'^2}{2ch}+\frac{ca''}{ah}-\frac{ca'h'}{2ah^2}+\frac{a'c'}{2ah}-\frac{ca'^2}{2a^2h}\Big)+\frac{W^2}{c^2}\Big(2-\frac{c''}{h}+\frac{c'h'}{2h^2}-\frac{a'c'}{2ah}\Big)\Big]\nonumber\\
&+\sqrt{ah}\,c\,\Big[4\Big(1-\frac{2\eta E^2}{ah}+\frac{2\eta W^2}{c^2}\Big)\Big(\frac{e^{\gamma}\Phi'^2}{2ah}-\frac{e^{-\gamma}Q_m^2}{2c^2}\Big)-2\eta_1\Big(\frac{E^2\Phi'^2}{a^2h^2}+\frac{Q_m^2W^2}{c^4}\Big)\Big].
\label{Lred}
\end{align}
Its Euler--Lagrange equations with respect to $(a,h,c,E,W,\Phi,\lambda)$ give Eqs.~\eqref{Weq_BF}--\eqref{condKR} and, for the couplings \eqref{couplings}, the general solution \eqref{function}.

\section*{Data and code availability}
The SymPy/NumPy scripts used for the derivations (reduced action, covariant brute-force checks, negative controls), for the thermodynamic checks, for the spectral and WKB quasinormal-mode calculations and for all figures are available from the author upon reasonable request.

\section*{Funding Statement}
This work received no external funding.
\section*{Conflicts of Interest}
The authors declare no conflicts of interest.

\bibliographystyle{apsrev4-2}
\bibliography{references}

\end{document}